\documentclass[letterpaper]{article} 
\usepackage{aaai2027}  
\usepackage[hyphens]{url}  
\usepackage{graphicx} 
\usepackage{natbib}  
\usepackage{caption} 
\usepackage{algorithm}
\usepackage{algorithmic}

\usepackage{newfloat}
\usepackage{listings}
\DeclareCaptionStyle{ruled}{labelfont=normalfont,labelsep=colon,strut=off} 
\floatstyle{ruled}
\newfloat{listing}{tb}{lst}{}
\floatname{listing}{Listing}

\usepackage{booktabs}
\usepackage{algorithm}
\usepackage{algorithmic}
\usepackage{enumitem}
\usepackage{amsmath}
\usepackage{booktabs}
\usepackage{multirow}
\usepackage{graphicx}
\title{Think Acoustically, Speak Expressively: Zero-Resource Agent-Driven Synthesis for Controllable Speech Dialogue}
\author{
    Siyuan Zhang\textsuperscript{\rm 1}\equalcontrib,
    Tianrui Wang\textsuperscript{\rm 1}\equalcontrib,
    Junyu Wang\textsuperscript{\rm 1},
    Jian Zong\textsuperscript{\rm 1},
    Peiyuan Jiang\textsuperscript{\rm 1},
    Xiaobao Wang\textsuperscript{\rm 1}\corresponding,
    Longbiao Wang\textsuperscript{\rm 1}\corresponding,
    Shihai Xiao\textsuperscript{\rm 2},
    Wang Geng\textsuperscript{\rm 2},
    Bo Wen\textsuperscript{\rm 2},
    Yuexian Hou\textsuperscript{\rm 1},
    Jianwu Dang\textsuperscript{\rm 3}
}
\affiliations{
    \textsuperscript{\rm 1}Tianjin Key Laboratory of Cognitive Computing and Application,
    School of Artificial Intelligence, Tianjin University, Tianjin, China\\
    \textsuperscript{\rm 2}Huawei Technologies Co., Ltd., Shenzhen, Guangdong, China\\
    \textsuperscript{\rm 3}Shenzhen Institute of Advanced Technology,
    Chinese Academy of Sciences, Shenzhen, China\\
    wangxiaobao@tju.edu.cn, longbiao\_wang@tju.edu.cn
}

\begin{document}

\maketitle

\begin{abstract}
Generating contextually appropriate expressiveness requires spoken language models to render complex, fine-grained nuances. While explicit control modeling addresses this, scaling annotated data is prohibitively expensive. Existing LLM-plus-TTS pipelines provide a scalable alternative, but often entangle speaker timbre with emotion, and assume—rather than verify—that the specified controls can be acoustically realized.
To overcome this, we propose EchoLoc, a zero-resource data generation paradigm dedicated to controllable, highly expressive synthesis. EchoLoc leverages a multi-agent collaboration framework to mine situated queries from fiction and plan hierarchical expressive specifications, including valence–arousal–dominance coordinates and explicit emotion trajectories. A dual-path synthesis strategy assigns global timbre and local affect to complementary disentangled configurations. To ensure these complex controls are acoustically realizable, an automated closed loop diagnoses synthesis failures and iteratively refines the specifications. 
Crucially, we use this high-quality corpus to train a Thinker-Talker dialogue model that embeds these explicit controls as an intermediate representation. Rather than a black-box generation, the model is trained to first think by predicting the explicit control variables based on context before it talks to render the acoustic speech. Experiments demonstrate that internalizing this explicit control planning significantly enhances the model's contextual appropriateness, making complex and controllable expressiveness a reality, while ablation studies confirm the contribution of closed-loop calibration.

\end{abstract}
\begin{links}
    \link{Code}{https://github.com/zwstyt/EchoLoc}
\end{links}

\section{Introduction}

Expressive interaction is central to human--machine communication.
End-to-end spoken language models (SLMs) can now produce fluent and semantically
faithful responses \cite{gpt4o,qwen3omni,qwen25omni}, approaching human competence
in \emph{what to say}. However, they still struggle with \emph{how to say it}: leading models exhibit low style adherence and naturalness under fine-grained emotional expression, affective shifts, and persona constraints \cite{vstyle,echomind}. Their semantic and affective understanding is not yet effectively translated into acoustic control.

\begin{figure}[t]
\centering
\includegraphics[width=\columnwidth]{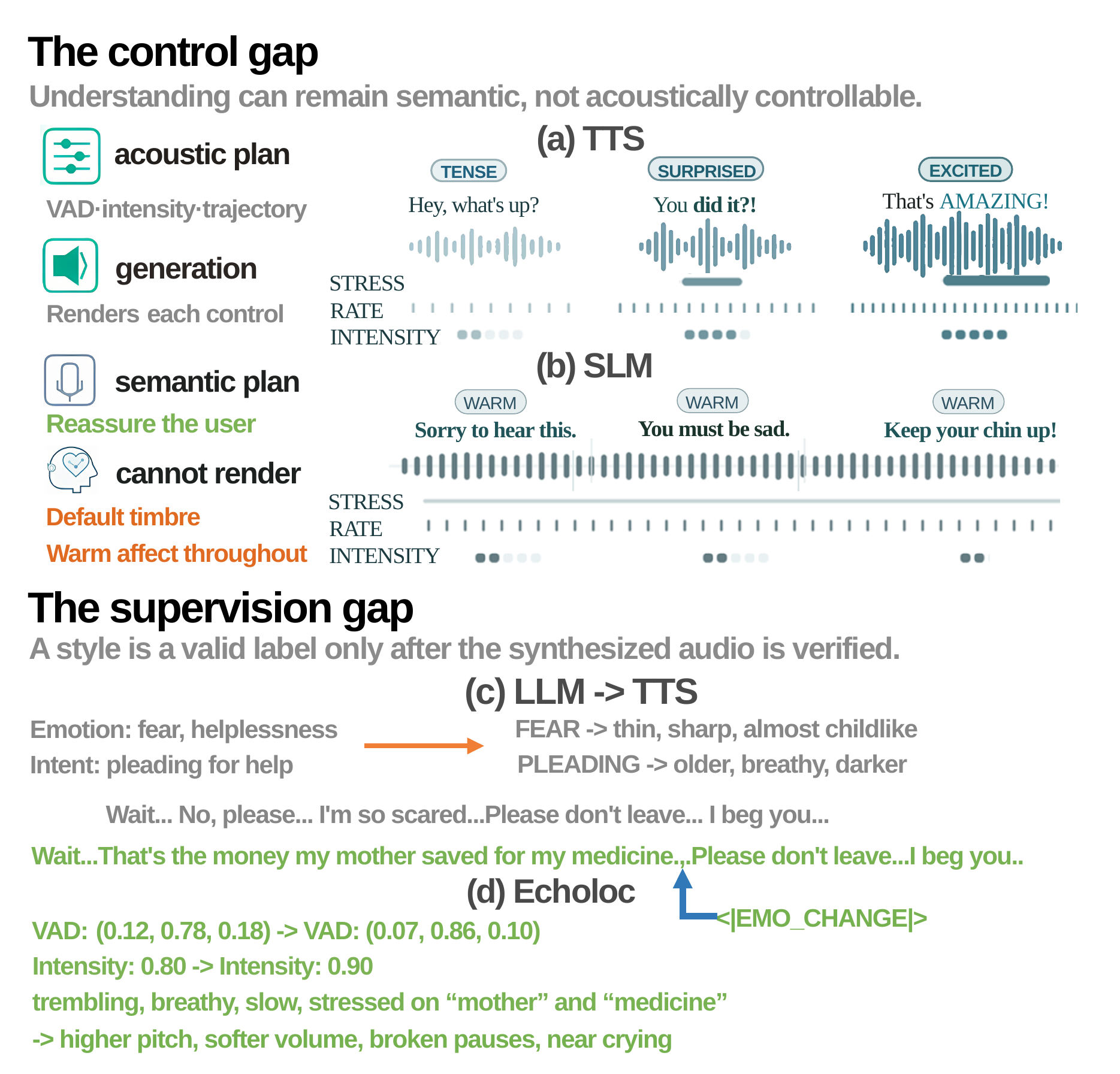}
\caption{Two gaps between understanding and expressive speech.
\textbf{Top:} TTS follows an intended contour (a), whereas an SLM collapses
understanding to text and produces flat speech (b).
\textbf{Bottom:} An LLM$\rightarrow$TTS pipeline may produce audio that does not
realize the intended contour (c); EchoLoc revises the control until the contour is
realized (d).}
\label{fig:gap}
\end{figure}

This gap is not caused by insufficient acoustic capacity. When acoustic controls
are externally specified, text-to-speech (TTS) systems support expressive synthesis from free-form style prompts \cite{instructtts,voxinstruct,cosyvoice2}, word-level emotion transitions \cite{wescon}, and continuous control in valence--arousal--dominance (VAD) space
\cite{emosphere,emospherepp}. 
An SLM, however, must infer such control from context, yet its expressive plan typically collapses to plain text (Figure~\ref{fig:gap}, top). Existing work tackles expressive SLMs through three approaches. \emph{Implicit} methods align representations with expressive intent \cite{saslm,goatslm}, but provide neither explicit controls nor specified targets.
\emph{Data} methods scale style-prompted dialogue corpora \cite{ultravoice,paras2s}, but reduce style to utterance-level labels, ignoring transitions. \emph{Reasoning} methods transfer think-before-speak from text models \cite{miniomni,miniomnireasoner,shanks}, but focus on semantic correctness rather than delivery. What is missing is dialogue supervision that maps context to explicit, \emph{acoustically executable} controls: VAD coordinates, intensity, and transition points \cite{indextts2}, with a lexicon bridging categorical affect and continuous coordinates \cite{nrcvad}.

No existing corpus provides such supervision. Constructing one manually requires a
predefined emotion taxonomy, studio recording, and dense annotation, making it
costly and difficult to scale across diverse dialogue contexts.
Synthetic data generation offers an alternative \cite{emovoice,speechcraft,emos}, but a naive LLM$\rightarrow$TTS pipeline fails in three respects (Figure~\ref{fig:gap}, bottom). First, an isolated LLM may assign emotion without grounding it in character context or motivation, as in pipelines that inject style into generic text \cite{textrolspeech}. Second, many generation paradigms favor fixed timbre--emotion pairings \cite{controlspeech}, hindering reliable mid-utterance affect shifts. Third, realizable controls are model- and timbre-dependent and must be determined empirically; pipelines may thus specify controls that the audio
cannot realize---acoustically fictional controls.

We present \textbf{EchoLoc}, an agent-driven, synthetic-only supervision paradigm to address these failures. Multiple agents mine queries from
narrative fiction, construct hierarchical Global/Control specifications containing
VAD coordinates, intensity, transition trajectories, and realize them through
dual-path synthesis that separates global timbre from local affect. EchoLoc then
listens to each audio, diagnoses control failures, applies targeted revisions,
and stores outcomes in a calibration memory. Unlike
memoryless rejection sampling, this closed loop uses prior critic outcomes to propose
more frequently accepted controls; unlike agentic control based on a fixed prototype library at
inference time \cite{agentsteertts}, it operates during data generation and adapts
without manual labels. We use the critic-filtered corpus to train a \textbf{Thinker--Talker} dialogue model through
supervised fine-tuning. Rather than mapping context directly to speech, the model
uses explicit expressive controls as an internal intermediate representation: the
Thinker first predicts a context-dependent control plan, and the Talker then renders speech conditioned on it. This think-before-speak mechanism in acoustic space
jointly learns expressive planning and rendering, without requiring an external
synthesizer at inference time.

Our contributions are summarized as follows:

\begin{enumerate}[label=\arabic*.,leftmargin=*,labelsep=0.6em,itemsep=0pt,parsep=0pt,topsep=0pt,partopsep=0pt]
\item We formulate expressive dialogue generation as translating contextual
understanding into acoustically executable controls and test whether an explicit
intermediate plan improves contextual appropriateness.
\item We introduce EchoLoc, an agent-driven data generation paradigm that combines
multi-agent collaboration with closed-loop calibration to construct situated,
controllable, critic-filtered expressive speech data without manual speech labels.
\item We train a Thinker--Talker model that uses explicit controls as an
intermediate representation, enabling a think-before-speak mechanism in acoustic
space that jointly learns expressive planning and rendering.
\item We evaluate fine-grained emotion expression, intra-utterance affect
transitions, and contextual appropriateness. Experiments show consistent
improvements in controllability and expressive dialogue delivery over the
backbone and mainstream SLMs.
\end{enumerate}

\begin{figure*}[t]
\centering
\includegraphics[width=\textwidth]{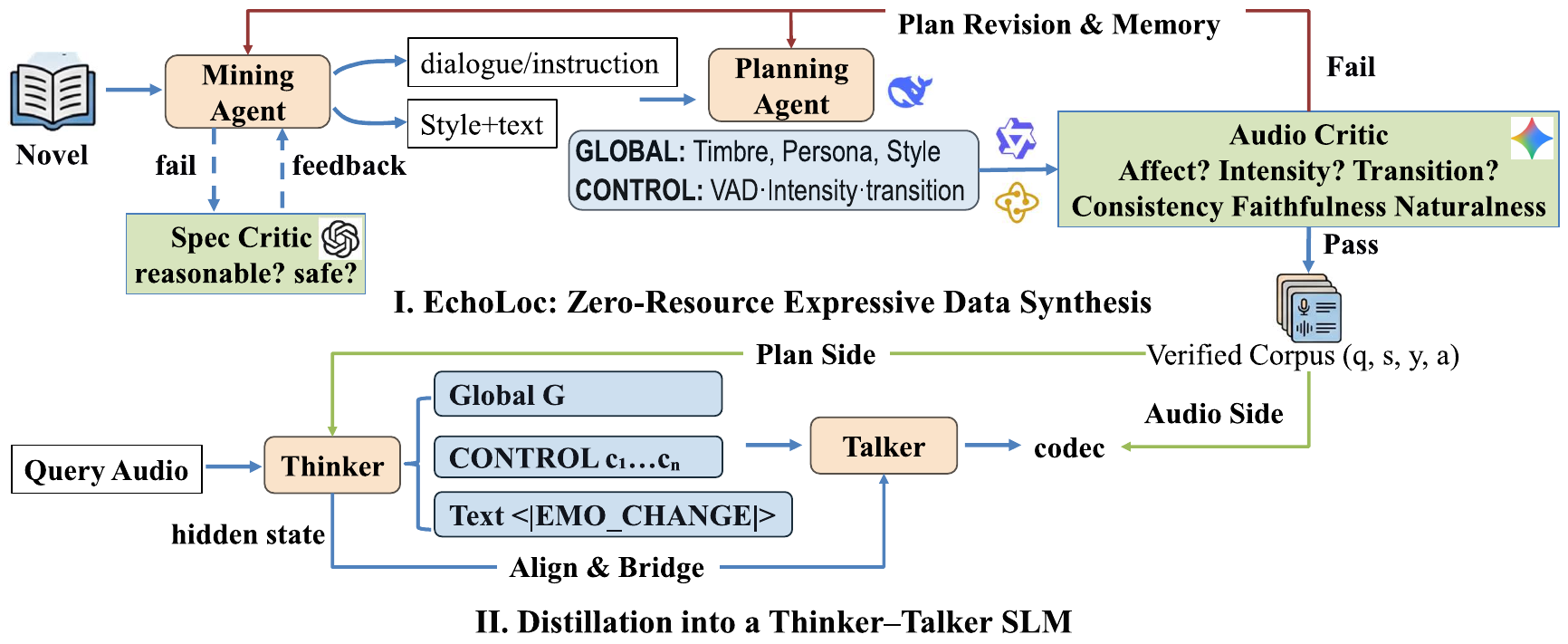}
\caption{\textbf{EchoLoc.}
\emph{Top:} Cooperating agents mine situated queries, construct hierarchical
Global/Control plans, and synthesize candidate responses. The Spec and Audio Critics
accept candidate samples and return diagnoses for memory-guided revision.
\emph{Bottom:} The critic-filtered corpus trains a Thinker--Talker model that first predicts
explicit controls and then renders speech.}
\label{fig:pipeline}
\end{figure*}

\section{Related Work}

\subsection{Expressive Spoken Language Models}
Spoken language models increasingly unify understanding and generation within a
single network \cite{speechgpt,moshi,llamaomni}, yet most progress concerns
\emph{what} is said rather than \emph{how} \cite{vstyle,ceaeval}. A representative backbone
is the Thinker--Talker design, where the Thinker reasons over multimodal input and
the Talker streams speech tokens \cite{qwen25omni,qwen3omni}. Notably, in the
released Qwen3-Omni, the Talker no longer consumes the Thinker's text, so the
reasoning trace need not reach rendering---an architectural break we repair.
Existing efforts fall into implicit representation alignment
\cite{saslm,goatslm}, style-prompted data scaling \cite{ultravoice,paras2s}, and
think-before-speak reasoning \cite{miniomnireasoner,shanks}. All are limited by the
interface: implicit alignment provides no steerable control, style prompts reduce
expression to utterance-level labels, and reasoning focuses on semantic correctness
rather than delivery. None provides an explicit, supervisable control surface between
understanding and rendering---the gap addressed by this work.

\subsection{Data Synthesis for Expressive Speech}
Because manual annotation of expressive speech is costly, synthesis has become a
practical alternative. EmoVoice shows that synthetic data alone can train a strong
emotional model \cite{emovoice}, while the closest prior work, UltraVoice, constructs
large-scale dialogue data by injecting styles into text and synthesizing the result
\cite{ultravoice}. Such pipelines have three limitations: affect is injected into
generic text rather than grounded in character and scene; controls are flat,
utterance-level attributes rather than hierarchical, acoustically grounded
specifications of VAD, intensity, and transition trajectories; and labels are
accepted without verifying that the synthesized audio realizes them, potentially
creating acoustically fictional supervision.

\subsection{Agentic Closed-Loop Data Pipelines}
Beyond speech, closed-loop agentic pipelines generate candidates, critique them, and
refine them without human labels. Some bootstrap instructions or reasoning traces and
retain samples that pass verification \cite{selfinstruct,wizardlm,star}; others
iterate on verbal or tool-grounded feedback \cite{reflexion,selfrefine,critic}, or
store outcomes in memory to inform later decisions \cite{voyager}. These methods
exploit the fact that verification is often cheaper than generation and that
experience can be reused across attempts. In speech, however, this principle has
only been applied at \emph{inference} time to steer a single TTS system against a
fixed prototype library \cite{agentsteertts}. It has not been used to construct
expressive dialogue data by empirically discovering which controls a synthesizer
realizes and carrying that knowledge forward as memory.

\section{Method}
\label{sec:method}

\subsection{Overview}
\label{sec:overview}

Given a spoken query $q$ and its retrieved narrative context $x$, EchoLoc must
decide both the response text $y$ and how it should be spoken (Figure~\ref{fig:pipeline}). We factor the
generation process into an explicit acoustic plan $s$ and audio tokens
$\mathbf a$:
\begin{equation}
\label{eq:factorization}
\begin{aligned}
P(\mathbf{a},s,y\mid q,x)
&=\underbrace{P_{\theta}(s,y\mid q,x)}_{\text{plan}}
\cdot
\underbrace{P_{\phi}(\mathbf{a}\mid y,G,C)}_{\text{render}},\\[-2pt]
&\hspace{3.7em}s=(G,C),\quad \tau\in G.
\end{aligned}
\end{equation}
$G$ contains global attributes such as timbre, persona, register, language, and
environment, while $C$ contains span-level affect, VAD coordinates, intensity, and
transition controls. The Talker therefore receives the response text together with
a synthesis-consumed control plan rather than a free-form style description.

Not every valid-looking plan can be audibly realized by a given synthesizer. For
synthesizer $\Phi$, timbre $\tau$, and acceptance rule $\operatorname{Acc}_\gamma$,
we define the empirical realizable region
\begin{equation}
\label{eq:realizable}
\mathcal{R}^{\gamma}_{\Phi,\tau}
=\{s\in\mathcal A:\exists\mathbf a\sim\Phi(s,\tau),
\operatorname{Acc}_{\gamma}(s,\mathbf a)=1\}
\subseteq\mathcal{A}.
\end{equation}
Because $\mathcal{R}^{\gamma}_{\Phi,\tau}$ is unknown and changes across
synthesizers and voices, EchoLoc discovers it through closed-loop synthesis and
criticism. A construction-time planner $P_\eta$ creates and repairs supervision,
but only the trained Thinker $P_\theta$ is used at inference:
\begin{equation}
\label{eq:teacherstudent}
\begin{gathered}
\underbrace{P_{\eta}(s,y\mid q,x,\mathcal M)}
_{\text{construction-time teacher}}\\[-2pt]
\Downarrow\ \text{accepted corpus }\mathcal D\\[-2pt]
\underbrace{P_{\theta}(s,y\mid q,x)}
_{\text{inference-time Thinker}}.
\end{gathered}
\end{equation}
$P_\eta$ constructs/revises supervision; $P_\theta$ learns only from accepted tuples
and is the sole inference-time planner.

\subsection{Narrative-Grounded Query Mining}
\label{sec:query}

EchoLoc retrieves emotionally salient fiction passages and summarizes each into
$x=(p,r,m)$, where $p$ is persona, $r$ is the scene and interlocutor relation, and
$m$ is the narrative motivation and affective pressure. A tool-using agent turns
these contexts into situated acoustic, role-play, and empathic queries. Queries
are filtered for executability, safety, and contextual coherence; failed cases are
revised before acoustic planning.

\subsection{Hierarchical Planning and Specification Criticism}
\label{sec:planning}

The construction planner first drafts a response and plan, retrieves similar prior
failures from memory, and then revises the plan:
\begin{equation}
\label{eq:planner}
\begin{aligned}
(y_0,s_0)&=P_{\eta}(q,x),\qquad
\mathcal M_{s_0}=\operatorname{Ret}(\mathcal M;s_0),\\
(y,s)&=P_{\eta}(q,x,\mathcal M_{s_0}),\quad s=(G,C),\\
G&=(\tau,p,\rho,\lambda_{\mathrm{lang}},\epsilon),\quad C=\{c_i\}_{i=1}^{n},\\
c_i&=(b_i,e_i,\mathbf z_i,\ell_i,\delta_i),\quad
\mathbf z_i=(v_i,a_i,d_i).
\end{aligned}
\end{equation}
The ordered spans $b_i$ partition $y$; $e_i$ is an emotion label, $\mathbf z_i$
is lexicon-grounded VAD \cite{nrcvad}, $\ell_i$ is intensity, and $\delta_i$
marks the next transition. A Spec Critic checks schema validity, span coverage,
contextual consistency, and legal controls before any audio is synthesized:

\begin{equation}
\label{eq:speccritic}
\begin{aligned}
&\mathbf u^S=C_S(q,x,y,s)
=(u_{\mathrm{sch}},u_{\mathrm{cov}},u_{\mathrm{ctx}},u_{\mathrm{ctl}})
\in[0,1]^4,\\
&J_S(q,x,y,s)=\boldsymbol{\alpha}^{\top}\mathbf u^S,\qquad
\mathbf{1}^{\top}\boldsymbol{\alpha}=1,\\
&G_S(q,x,y,s)=\mathbf{1}[u_{\mathrm{sch}}=1]\,
\mathbf{1}[u_{\mathrm{cov}}=1]\,
\mathbf{1}[J_S\geq\gamma_S].
\end{aligned}
\end{equation}
Low-scoring fields are repaired locally. This stage validates the symbolic plan
but does not judge whether the requested acoustics are perceptible.

\subsection{Dual-Path Full-Utterance Synthesis}
\label{sec:synthesis}

$C$ requires local transitions while $G$ requires stable identity; a single
synthesizer may entangle them:
\begin{equation}
\label{eq:coupling}
\mathbf{a}=\Phi(y,G,C)
\end{equation}
where $\mathrm{id}(\mathbf{a})$ denotes perceived speaker identity.

The \textbf{Design} path $\Phi_G$ prioritizes global timbre/persona; the
\textbf{Custom} path $\Phi_C$ prioritizes local affect/transitions
\cite{indextts2,controlspeech}. Both receive the same response and speaker prompt and
return complete waveforms:
\begin{equation}
\label{eq:dualpath}
\mathcal B(y,s)=
\{\mathbf a_G=\Phi_G(y,G),\
\mathbf a_C=\Phi_C(y,G,C)\}.
\end{equation}
No samples, spans, phases, or codec tokens are fused: the next stage selects one
complete candidate after auditing identity and local realization. Equation~\eqref{eq:coupling}
is motivation; identity drift is evaluated directly, not differentiated.

\subsection{Cascaded Audio Criticism and Agentic Calibration}
\label{sec:calib}

The symbolic boundary $b_i$ becomes an acoustic interval only after synthesis. A
text--audio aligner $A$ and structured attribute extractor $E$ define
\begin{equation}
\label{eq:realizedplan}
\begin{aligned}
t_i&=A(\mathbf a,y,b_i)=[t_i^{\mathrm{s}},t_i^{\mathrm{e}}],\\
\hat{s}&=E(\mathbf a,y,A)=(\hat G,\hat C),\\
\hat c_i&=(b_i,\hat t_i,\hat e_i,\hat{\mathbf z}_i,
\hat\ell_i,\hat\delta_i),\\
\mathbf z_s(t)&=\operatorname{Interp}\{(t_i,\mathbf z_i)\}_{i=1}^{n},\\[-2pt]
\hat{\mathbf z}_a(t)
&=\operatorname{Interp}\{(\hat t_i,\hat{\mathbf z}_i)\}_{i=1}^{n}.
\end{aligned}
\end{equation}
Here $\hat t_i$ is the transition interval inferred from audio, while $t_i$ is the
interval induced by aligning the planned text span. This separates text segmentation
from realized timing and provides planned/observed trajectories for boundary error
and smoothness analyses. $E$ is the structured output of the audible-level analysis,
not an additional planner.

The Audio Critic operates after synthesis and compares a complete waveform with the
planned and inferred structures:
\begin{equation}
\label{eq:audiocritic}
\begin{aligned}
\mathbf u^A&=C_A(\mathbf a;s,y)\\
&=(u_{\mathrm{aff}},u_{\mathrm{int}},u_{\mathrm{tr}},
u_{\mathrm{id}},u_{\mathrm{cnt}},u_{\mathrm{nat}})
\in[0,1]^6,\\
J_A(\mathbf a;s,y)&=\boldsymbol{\omega}^{\top}\mathbf u^A,\qquad
\mathbf{1}^{\top}\boldsymbol{\omega}=1,\\
G_A(\mathbf a)&=\prod_{k\in\mathcal H}
\mathbf{1}[u_k\geq\gamma_k],\quad
\mathcal H=\{\mathrm{id},\mathrm{cnt},\mathrm{nat}\}.
\end{aligned}
\end{equation}
The components measure affect/VAD realization, intensity, transition timing, speaker
identity, content faithfulness, and naturalness. Raw judgments are normalized to
$[0,1]$ before aggregation. The weights are chosen on a held-out development set and
frozen during corpus construction; they are not learned with the downstream SLM.
$G_A$ prevents identity drift, content error, or poor naturalness from being hidden by
high affect scores. The two critics are composed serially:
\begin{equation}
\label{eq:accept}
\begin{aligned}
\mathbf a^\star&=\arg\max_{\mathbf a\in\mathcal B}J_A(\mathbf a),\\
\operatorname{Acc}_{\gamma}(\mathbf a^\star)
&=G_S\,G_A(\mathbf a^\star)
\mathbf{1}[J_A(\mathbf a^\star)\geq\gamma].
\end{aligned}
\end{equation}
Thus neither an invalid plan nor a failed audio hard constraint can be rescued by the
average score; with $\gamma=0.72$, $\mathbf a^\star$ is retained only when
$\operatorname{Acc}_{\gamma}=1$.

If neither path passes, we first resample synthesis up to three times with the plan
fixed, separating stochastic rendering failure from specification failure. Persistent
failure is decomposed into field-level discrepancies:
\begin{equation}
\label{eq:diagnose}
\begin{aligned}
\boldsymbol{\Delta}(s,\hat s)
&=(d_e,d_{\mathrm{VAD}},d_{\mathrm{int}},d_{\mathrm{tr}},d_{\mathrm{id}}),\\
D(s,\hat s)&=\boldsymbol{\beta}^{\top}\boldsymbol{\Delta}(s,\hat s),
\quad\mathbf{1}^{\top}\boldsymbol{\beta}=1,\\
d&=\arg\max_r\ \beta_r\Delta_r,\\
(y',s')&=R(y,s,d,\operatorname{Ret}(\mathcal M;s)).
\end{aligned}
\end{equation}
The discrepancies compare emotion labels, aligned VAD trajectories, intensity,
transition boundaries, and speaker identity. Their dominant normalized contribution
$d$ identifies a short span, sub-audible intensity/VAD, emotion mismatch, missing
transition, or timbre--affect interference. The repair re-segments text, raises
intensity, projects VAD toward a realized neighbor, relabels emotion, or switches
synthesis path.

\paragraph{Experience memory.}
For a failed plan, let
$\bar C_s=\{(e_i,\ell_i,\mathbf z_i,\delta_i)\}_{i=1}^{n}$,
$k_s=(\lambda_{\mathrm{lang}},\tau,\bar C_s)$, and
$m_f=(k_s,s,\hat s,d)$. Retrieval and bounded update are
\begin{equation}
\label{eq:memory}
\begin{aligned}
r(s,m)&=\operatorname{sim}(k_s,k_m)+\mu_f\log(1+n_m)-\mu_r\operatorname{age}(m)\\
\operatorname{Ret}(\mathcal M;s)
&=\operatorname{TopK}_{m\in\mathcal M_{\lambda,\tau}}r(s,m),\\
\mathcal M&\leftarrow
\operatorname{Cap}_B\!\left(
\operatorname{Dedup}(\mathcal M\cup\{m_f\})\right).
\end{aligned}
\end{equation}
Memory is global but retrieved within language--timbre buckets. It stores persistent
failures rather than accepted samples; duplicate keys increment frequency $n_m$.
Within a bucket, $\operatorname{sim}$ combines categorical matches with normalized
VAD, intensity, and transition similarity. Frequency and recency affect retrieval;
$\operatorname{Cap}_B$ evicts the lowest-priority records at capacity. This shifts proposals toward
$\mathcal R^\gamma_{\Phi,\tau}$ without claiming that the region is analytically
recovered. Only accepted tuples enter training; critic--human agreement and coverage
controls are evaluated in the experiments and the Supplement.

\paragraph{Construction loop.}
For each $(q,x)$, $P_\eta$ proposes $(y,s)$; the Spec Critic repairs it until $G_S=1$;
the two paths generate $\mathcal B$; and the Audio Critic selects $\mathbf a^\star$.
A passing tuple is added to $\mathcal D$. Otherwise, EchoLoc retries synthesis, then
infers $\hat s$, diagnoses the dominant discrepancy, revises $(y,s)$, and updates
$\mathcal M$ before the next attempt.

\subsection{Training the Thinker--Talker SLM}
\label{sec:training}

The accepted corpus is
$\mathcal D=\{(q,x,s,y,\mathbf a^\star):
\operatorname{Acc}_{\gamma}(q,x,y,s,\mathbf a^\star)=1\}$.
$P_\theta$ therefore imitates the \emph{acceptance-conditioned} outputs of
construction-time $P_\eta$, not its raw proposals: failed or unrealized teacher plans
never become Thinker targets.
We serialize the explicit interface as
$\mathbf z=\operatorname{Ser}(G,y,\{c_i\})$, interleaving the global
\texttt{style}, response text, and span-level emotion-change markers. The Thinker
predicts this sequence, and the Talker predicts accepted audio-codec tokens from it:
\begin{equation}
\label{eq:training}
\begin{aligned}
\mathcal L_{\mathrm{thk}}
&=-\sum_t\log P_\theta(z_t\mid\mathbf z_{<t},q,x),\\
\mathcal L_{\mathrm{tlk}}
&=-\sum_t\log P_\phi(\mathbf a_t\mid\mathbf a_{<t},\mathbf z),\\
\mathcal L_{\mathrm{main}}
&=\mathcal L_{\mathrm{tlk}}+\lambda\mathcal L_{\mathrm{thk}}.
\end{aligned}
\end{equation}
Because $\mathbf z=\operatorname{Ser}(G,y,C)$, the Talker loss instantiates
$P_\phi(\mathbf a\mid y,G,C)$ in Eq.~\eqref{eq:factorization}, while the Thinker
predicts controls in $\mathcal A$ rather than a free-form emotion description.
The discrete interface is interpretable and intentionally non-differentiable: no
gradient is passed through sampled $\mathbf z$. At inference, the Thinker first emits
$\mathbf z$ and the Talker renders $\mathbf a$ from it, implementing
think-before-speak without the construction-time planner, critics, or synthesizers.
The perceptual validity of $\mathcal D$ remains empirical and is assessed through the
critic--human validation reported in the experiments.

\begin{table*}[t]
\centering
\begingroup
\small
\setlength{\tabcolsep}{0.9mm}
\renewcommand{\arraystretch}{1.08}
\begin{tabular}{@{}ll*{17}{c}@{}}
\toprule
& &
\multicolumn{1}{c}{VStyle} &
\multicolumn{6}{c}{Acoustic Attributes} &
\multicolumn{4}{c}{Instruction} &
\multicolumn{2}{c}{Role-Play} &
\multicolumn{4}{c}{Empathy} \\
\cmidrule(lr){3-3}\cmidrule(lr){4-9}\cmidrule(lr){10-13}\cmidrule(lr){14-15}\cmidrule(lr){16-19}
Model & Lang.
& Ovr. & Age & Spd. & Gen. & Emo. & Pit. & Vol.
& Cmp. & Emo. & Sty. & Var. & Scn. & Chr.
& Ang. & Sad & Anx. & Joy \\
\midrule
\multirow{2}{*}{Qwen2.5-Omni}
 & en & 2.94 & 3.04 & 2.40 & 3.29 & 2.88 & 2.45 & 3.10
      & 2.23 & 2.14 & 2.49 & 1.93 & 2.01 & 1.93
      & 4.36 & 4.73 & 4.97 & 4.89 \\
 & zh & 3.02 & 2.67 & 2.50 & 3.25 & 2.50 & 2.40 & 2.50
      & 2.38 & 2.33 & 1.99 & 1.96 & 2.98 & 2.27
      & 4.20 & 4.76 & 4.83 & 4.80 \\
\addlinespace[1pt]
\multirow{2}{*}{GPT-4o Audio}
 & en & 4.05 & 3.67 & 3.45 & 2.79 & 4.00 & 3.60 & 4.10
      & 3.27 & 3.93 & 4.23 & 4.07 & 3.89 & 3.83
      & 4.95 & 4.90 & \textbf{5.00} & 4.54 \\
 & zh & 3.87 & 3.42 & 3.10 & 3.50 & 3.83 & 3.35 & 3.90
      & 3.22 & 3.37 & 3.51 & 3.11 & 3.89 & 3.90
      & 4.75 & 4.83 & 4.67 & 4.80 \\
\addlinespace[1pt]
\multirow{2}{*}{Doubao-Realtime}
 & en & 4.11 & 4.04 & 3.75 & 3.52 & 4.17 & 3.30 & 3.30
      & 3.72 & 3.93 & 3.90 & 3.70 & \textbf{4.47} & 4.09
      & 4.64 & 4.48 & 4.67 & 4.91 \\
 & zh & 4.16 & 4.00 & 3.60 & 3.54 & 4.25 & 3.40 & \textbf{4.05}
      & 3.70 & \textbf{4.13} & \textbf{4.11} & \textbf{3.76} & 4.32 & 3.73
      & \textbf{4.95} & 4.87 & 4.77 & \textbf{5.00} \\
\midrule
\multirow{2}{*}{Qwen3-Omni (backbone)}
 & en & 3.43 & 3.12 & 3.75 & 3.25 & 3.75 & 2.75 & 3.25
      & 2.62 & 2.61 & 3.00 & 2.23 & 2.84 & 2.76
      & 4.98 & \textbf{5.00} & \textbf{5.00} & \textbf{4.97} \\
 & zh & 3.28 & 3.17 & 3.45 & 2.96 & 3.38 & 2.05 & 3.40
      & 2.58 & 2.25 & 2.35 & 1.61 & 2.78 & 3.21
      & 4.80 & 4.93 & 4.80 & 4.83 \\
\addlinespace[1pt]
\multirow{2}{*}{\quad $-$ Novel grounding}
 & en & 4.11 & 3.59 & 3.70 & 4.26 & 3.96 & 4.08 & 3.86
      & 3.43 & 3.81 & 3.98 & 3.64 & 3.83 & 4.02
      & 4.91 & 4.86 & 4.97 & 4.88 \\
 & zh & 3.99 & 4.08 & 3.73 & 4.08 & 3.56 & 3.94 & 3.40
      & 3.53 & 3.52 & 3.36 & 3.20 & 3.91 & 3.85
      & 4.84 & 4.95 & 4.82 & 4.91 \\
\addlinespace[1pt]
\multirow{2}{*}{\quad Semantic-Plan}
 & en & 3.72 & 3.22 & 2.86 & 3.70 & 3.48 & 3.59 & 3.38
      & 3.17 & 3.16 & 3.33 & 2.94 & 3.24 & 3.72
      & 4.88 & 4.81 & 4.96 & 4.85 \\
 & zh & 3.57 & 3.11 & 2.94 & 3.46 & 3.26 & 3.23 & 2.70
      & 2.87 & 2.92 & 2.76 & 2.97 & 3.39 & 3.40
      & 4.83 & 4.92 & 4.80 & 4.97 \\
\addlinespace[1pt]
\multirow{2}{*}{\quad UltraVoice data}
 & en & 4.01 & 3.39 & 3.36 & 3.88 & 3.94 & 3.89 & 4.09
      & 3.38 & 3.81 & 3.69 & 3.52 & 3.72 & 3.85
      & 4.95 & 4.84 & 4.90 & 4.82 \\
 & zh & 3.88 & 3.79 & 3.43 & 4.00 & 3.55 & 3.70 & 3.42
      & 3.36 & 3.42 & 3.18 & 2.94 & 3.76 & 3.78
      & 4.81 & 4.89 & \textbf{4.98} & 4.85 \\
\addlinespace[1pt]
\multirow{2}{*}{\quad $-$ Calibration}
 & en & 4.07 & 3.54 & 3.52 & 4.26 & 3.96 & 4.20 & 3.99
      & 3.43 & 3.79 & 3.86 & 3.59 & 3.70 & 3.90
      & 4.93 & 4.80 & 4.96 & 4.87 \\
 & zh & 3.94 & 3.62 & 3.37 & 3.85 & 3.79 & 3.89 & 3.46
      & 3.63 & 3.33 & 3.35 & 3.12 & 3.77 & 3.95
      & 4.86 & \textbf{4.97} & 4.83 & 4.92 \\
\addlinespace[1pt]
\multirow{2}{*}{\quad \textbf{EchoLoc (full)}}
 & en & \textbf{4.57} & \textbf{4.17} & \textbf{3.85} & \textbf{4.88} & \textbf{4.75} & \textbf{4.75} & \textbf{4.80}
      & \textbf{4.00} & \textbf{4.42} & \textbf{4.55} & \textbf{4.10} & 4.35 & \textbf{4.67}
      & \textbf{5.00} & 4.97 & \textbf{5.00} & 4.89 \\
 & zh & \textbf{4.44} & \textbf{4.46} & \textbf{4.10} & \textbf{4.83} & \textbf{4.42} & \textbf{4.80} & 4.00
      & \textbf{4.00} & 4.08 & 3.86 & \textbf{3.76} & \textbf{4.48} & \textbf{4.73}
      & 4.55 & 4.86 & 4.80 & 4.91 \\
\bottomrule
\end{tabular}
\par
\endgroup
\caption{VStyle results. ``Ovr.'' denotes the official VStyle overall score,
computed as the equally weighted average of the four task categories: Acoustic
Attributes, Instruction, Role-Play, and Empathy. The lower block shares one
backbone and data budget; each intermediate row replaces or removes the indicated
component or data source.
}
\label{tab:vstyle}
\end{table*}

\section{Experimental Setup}
\label{sec:setup}

From public-domain fiction, we mine 20.8K contexts and 20K situated queries
(10.4K English / 9.6K Chinese). First-pass critic acceptance is 79.0\%; revision recovers another 13.7\%, yielding 18.5K tuples (76.4 hours). Of these, 46.2\% contain an intra-utterance transition. No manually
annotated real conversational speech is used.

\paragraph{Backbone and implementation.}
We fine-tune Qwen3-Omni \cite{qwen3omni}. DeepSeek-V4 and Gemini~2.5~Pro drive planning and audio assessment; IndexTTS2 \cite{indextts2} and 
Qwen3TTS-VD implement the Custom and Design paths. 
Gemini 2.5 Pro serves as both the construction critic and the VStyle judge. It checks audio against the proposed controls during construction and scores instruction adherence under separate prompts during evaluation.
The Thinker uses LoRA ($r{=}16,\alpha{=}32$); the Talker updates its conditioning path and decoder. AdamW uses peak LR $10^{-6}$, cosine decay, batch 16, three seeds. Full training details are in the Technical Supplement.

\paragraph{Benchmarks.}
VStyle \cite{vstyle} covers acoustic attributes, instructions, role-play, and
empathy. To test transfer beyond constructed prompts, we freeze 240
MSP-Conversation turns from 32 speakers and evaluate without fine-tuning.

\paragraph{Five-dimensional MOS protocol.}
In a paired, randomized, double-blind MOS study, 36 proficient headphone users each
rate 40 pairs; every sample receives six ratings. Three attention checks filter
low-quality raters. Five axes measure emotion (ESMOS), intensity (IEMOS), trajectory
(TTMOS), persona/voice (PVMOS), and naturalness/content (NCMOS). Ratings target
contextual and expressive appropriateness. We use listener/item-clustered
95\% CIs, Krippendorff's $\alpha$, and Holm-corrected paired tests.

\paragraph{Rendering metrics.}
On 2,414 spans from 535 dialogues, we report AutoPCP and variance, emotion2vec and
audonnx similarity, trajectory unsmoothness, and WER. We audit train--test overlap
and repeat with human and non-teacher references. Two additional 300-item sets use
CosyVoice2 and Seed-TTS references excluded from training and critic development.

\paragraph{Baselines.}
We compare with Qwen3-Omni, Qwen2.5-Omni \cite{qwen25omni}, GPT-4o Audio \cite{gpt4o},
and
Doubao-Realtime;\footnote{\url{https://ark.volcengine.com/region:cn-beijing/model/detail?name=doubao-realtime},
accessed July 25, 2026.} Qwen3TTS-VD is the controllable TTS reference, and
UltraVoice \cite{ultravoice} is retrained on our backbone. Five matched-data,
matched-budget variants isolate plan prediction and consumption.

\paragraph{Validity and matched controls.}
We freeze the Audio Critic before a 720-item audit and an independent 300-item
holdout, each labeled by three annotators. To separate targeted calibration from
generic filtering, three 18.5K-tuple conditions match attributes and text
(JS$\leq$.015) and use identical three-seed training budgets.

\paragraph{Statistics and efficiency.}
Gemini~2.5~Pro judges randomized, identity-blinded items three times. We use 10,000
paired item bootstraps, paired tests with Holm correction, effect sizes, and
judge--human correlations.

\section{Results}
\label{sec:exp}

\subsection{Expressive Interaction}
\label{sec:main}

EchoLoc raises the four-category VStyle overall from 3.43 to 4.57 in English and
3.28 to 4.44 in Chinese (Table~\ref{tab:vstyle}), with especially large gains in
pitch, emotion, variation, and role-play grounding. The overall VStyle gain over
Qwen3-Omni is $1.151$
(95\% CI $[1.018,1.284]$), with similar English/Chinese effects.
The four empathy columns are near ceiling for both systems (4.91 vs.\ 4.87 on
average) and are reported separately rather than used as acoustic-control evidence.

\subsection{Isolating the Explicit Planning Interface}
\label{sec:interface}

For each VStyle query, the construction pipeline produces a reference Style, which the Spec Critic validates. The same Style yields 4.19 with the pretrained Talker and 4.58 with the EchoLoc-adapted Talker (Table~\ref{tab:interface}). With a predicted plan, VStyle reaches 4.50 when the Talker uses it and 3.95 when it ignores it. Plan Acc. is the fraction of predicted Styles that pass the Spec Critic’s checks for appropriateness, specificity, and executability.

\begin{table}[t]
\centering\small
\setlength{\tabcolsep}{2pt}
\renewcommand{\arraystretch}{1.06}
\begin{tabular}{@{}lcccc@{}}
\toprule
Variant & VStyle$\uparrow$ & MOS$\uparrow$ & PCP$\uparrow$ & Plan Acc.$\uparrow$ \\
\midrule
Direct SFT (no plan)       & $3.86{\pm}.07$ & 3.69 & 2.45 & n/a \\
Control-only (oracle input)& $4.19{\pm}.06$ & 4.17 & 2.73 & n/a \\
Plan predicted, not used   & $3.95{\pm}.08$ & 3.87 & 2.51 & .84 \\
Predicted plan (full)      & $\mathbf{4.50{\pm}.08}$ & \textbf{4.39} & \textbf{2.875} & \textbf{.86} \\
Oracle plan at inference   & $4.58{\pm}.06$ & 4.48 & 2.95 & 1.00 \\
\bottomrule
\end{tabular}
\caption{Interface-isolating baselines with identical filtered data and backbone.}
\label{tab:interface}
\end{table}

\subsection{Rendering Fidelity Under Explicit Control}
\label{sec:render}

Under identical controls, EchoLoc improves the backbone by 25.0\% PCP and
14.6\%/52.6\% emotion similarity, while reducing prosodic variance by 34.0\%
(Table~\ref{tab:render}). Lower trajectory unsmoothness shows that this is not achieved
through abrupt changes. EchoLoc exceeds Qwen3TTS-VD on PCP and embedding fidelity,
although the teacher retains a small WER advantage (1.972 vs.\ 2.019). Human/non-teacher references lower absolute similarity but preserve the ranking.

\begin{table*}[t]
\centering
\setlength{\tabcolsep}{8pt}
\renewcommand{\arraystretch}{1.08}
\begin{tabular}{@{}lccccccc@{}}
\toprule
Model & Mean PCP$\uparrow$ & Var.$\downarrow$ & e2v$\uparrow$ & aud$\uparrow$
& e2v$_{\mathrm{u}}\downarrow$ & aud$_{\mathrm{u}}\downarrow$ & WER$\downarrow$ \\
\midrule
Qwen3-Omni
& 2.2997 & 0.3180 & 0.7328 & 0.4094 & 0.1647 & 0.1213 & 2.8070 \\
Qwen3TTS-VD
& 2.6918 & 0.2582 & 0.8160 & 0.5893 & 0.1404 & 0.1134 & \textbf{1.9720} \\
\textbf{EchoLoc}
& \textbf{2.8747} & \textbf{0.2098} & \textbf{0.8397} & \textbf{0.6246}
& \textbf{0.1282} & \textbf{0.1044} & 2.0192 \\
\bottomrule
\end{tabular}
\caption{Rendering fidelity against reference delivery. All systems receive the same
explicit control instruction. The 2,414 spans and 535 dialogues are fixed across
systems; non-teacher-reference results are reported in the supplement.}
\label{tab:render}
\end{table*}

\subsection{Five-Dimensional MOS Evaluation}
\label{sec:mos}

Listeners rated EchoLoc highest on all five dimensions (Table~\ref{tab:human-mos}).
Compared with Doubao-Realtime, the gains were largest for emotion (.50),
intensity (.54), and trajectory (.51). EchoLoc also outperformed both the
UltraVoice-data and no-calibration variants on every dimension.
Inter-rater reliability ranged from .66 to .76.

\begin{table}[t]
\centering\small
\setlength{\tabcolsep}{2pt}
\begin{tabular}{@{}lccccc@{}}
\toprule
Model & ESMOS & IEMOS & TTMOS & PVMOS & NCMOS \\
\midrule
Qwen3-Omni      & 3.02 & 2.88 & 2.91 & 3.39 & 3.82 \\
GPT-4o Audio    & 3.82 & 3.71 & 3.67 & 3.90 & 4.24 \\
Doubao-Realtime & 3.96 & 3.84 & 3.80 & 4.03 & 4.31 \\
UltraVoice data & 3.89 & 3.74 & 3.70 & 3.96 & 4.12 \\
$-$ Calibration & 4.03 & 3.92 & 3.89 & 4.04 & 4.16 \\
\textbf{EchoLoc} & \textbf{4.46} & \textbf{4.38} & \textbf{4.31}
                 & \textbf{4.25} & \textbf{4.55} \\
\bottomrule
\end{tabular}
\caption{Human evaluation results on five dialogue-oriented MOS dimensions.
95\% CIs range from $\pm 0.09$ to $\pm 0.16$.}
\label{tab:human-mos}
\end{table}

\subsection{External Validity, Statistical Reliability, and Cost}
\label{sec:external}

On 240 zero-shot MSP-Conversation turns from 32 real speakers, EchoLoc improves over
the strongest alternative from .536 to .641 VAD correlation, .588 to .684 emotion
F1, and 3.91 to 4.27 ESMOS; VAD MAE falls from .151 to .118. Hence, fiction-derived
supervision transfers to natural dialogue. With unseen CosyVoice2/Seed-TTS references,
PCP is 2.70/2.66 versus 2.27/2.25 and ESMOS is 4.16/4.11 versus 3.05/3.02. Real-speaker
references preserve the margin (2.55 vs.\ 2.18 PCP; 4.03 vs.\ 3.00 ESMOS), reducing
the teacher-selection explanation.

All acoustic, instruction, role-play, and language comparisons remain significant
after Holm correction; empathy is near ceiling and shows no reliable difference.
Judge--human Pearson correlations are .719--.802. EchoLoc adds 94 plan tokens and raises latency from 3.24 to 3.83\,s
(18\%), TTFA from .91 to 1.17\,s, and memory from 39.2 to 42.8\,GB. Failure-only retry
costs 4.49\,s, making the gain moderate rather than free.

\subsection{Audio-Critic Validity}
\label{sec:critic-validity}

Three annotators independently rated each item. Accept and emotion F1 were
similar on the frozen audit and the post-freeze holdout (Table~\ref{tab:critic}).
On the pooled set, accepted and rejected items differed by 1.64 MOS points
(Fleiss' $\kappa=.71$, Krippendorff's $\alpha=.69$). Correlations with human
ratings were .781/.817/.739 for VAD and .835 for intensity (Supplement).
These estimates apply to the stratified audit sample.

\begin{table}[t]
\centering\small
\setlength{\tabcolsep}{3.2pt}
\begin{tabular}{@{}lcccc@{}}
\toprule
Subset & $N$ & Accept F1 & Emo. F1 & MOS $\Delta$ \\
\midrule
Frozen audit & 720  & .872 & .811 & +1.67 \\
New holdout  & 300  & .858 & .798 & +1.58 \\
Combined     & 1020 & \textbf{.868} & \textbf{.807} & \textbf{+1.64} \\
\bottomrule
\end{tabular}
\caption{Audio Critic agreement with three independent annotators per item.}
\label{tab:critic}
\end{table}

\subsection{Component Ablations}
\label{sec:abl}

Each variant in Table~\ref{tab:vstyle} holds the backbone, budget, and data volume
fixed while replacing one stage.

\paragraph{Novel grounding (mining).}
Context-free queries reduce scene/character scores from 4.35/4.67 to 3.83/4.02
in English and 4.48/4.73 to 3.91/3.85 in Chinese. The larger character drop indicates
that situated mining supplies information not recoverable from an isolated query.

\paragraph{Grounded plan (planning).}
Replacing executable controls with free-form style text underperforms EchoLoc on
every acoustic, instruction, and role-play subdimension, showing that generic semantic
reasoning is weaker than a plan whose fields are consumed acoustically.

\paragraph{Dual-path synthesis.}
With same backbone and data budget, EchoLoc scores 4.57/4.44 on English/Chinese VStyle overall, compared with 4.01/3.88 for training on UltraVoice data. This comparison evaluates the full data-construction pipeline. Isolating the contribution of each synthesis path would require matched Design-only and Custom-only runs.

\begin{figure}[t]
\centering
\includegraphics[width=\columnwidth]{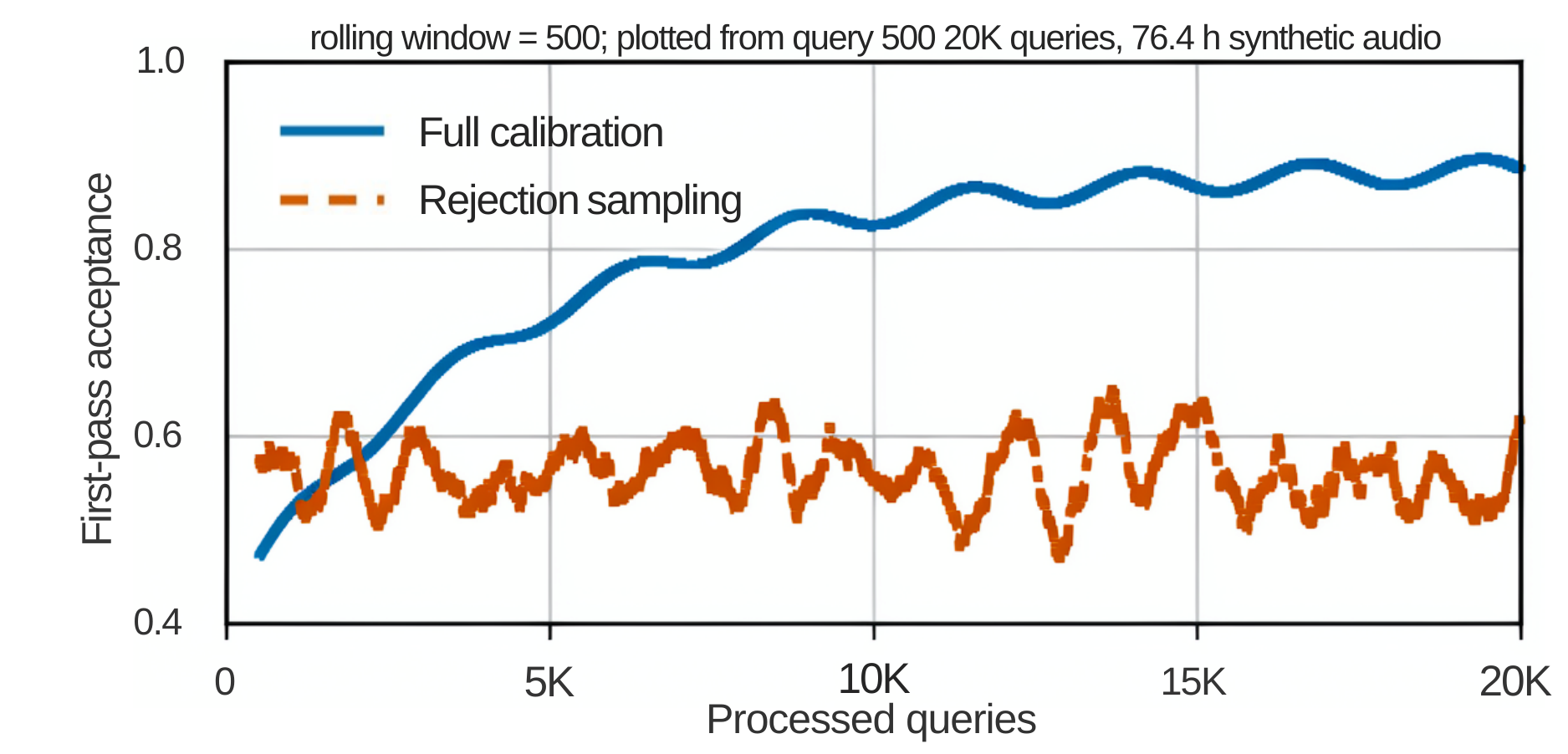}
\caption{Audio-Critic first-pass acceptance over the 20K-query
construction run.}
\label{fig:convergence}
\end{figure}

\paragraph{Calibration (agent).}
First-pass acceptance rises to .88 with memory but remains near .55 without it
(Figure~\ref{fig:convergence}). In 18.5K-tuple, three-seed controls matched for
proposal attributes and text (JS$\leq$.015), full calibration improves over
quality-only filtering in VStyle (4.50 vs.\ 4.01), PCP (2.87 vs.\ 2.64), and
trajectory unsmoothness (.128 vs.\ .142), while lowering WER from 2.12 to 2.02.
Final audio naturalness is treated as an outcome and covariate rather than a
matched input variable; naturalness-controlled contrasts remain significant
(Supplement). Because sample count and proposal attributes are controlled and VA
coverage drops only 2.7 points with all emotion/timbre categories retained, the
gain is better explained by realizability-aware revision than by generic cleaning
or collapse toward easy controls.

\section{Conclusion}
\label{sec:conclusion}

EchoLoc addresses the gap between understanding an expressive response and rendering
it by making delivery an explicit, acoustically executable interface. The pipeline
grounds queries in narrative context, separates global timbre from local affect,
revises controls using audible outcomes, and trains a Thinker--Talker model to consume the resulting plan.

The experiments show that critic acceptance agrees with independent
listeners and separates high- from low-MOS audio. Matched-data baselines then show that strong audio alone is
insufficient: gains require the Talker to consume the predicted plan. Equal-size,
distribution-matched calibration controls further separate realizability-aware
revision from generic quality filtering. Improvements persist in paired human MOS, zero-shot real dialogue, two strictly unseen TTS systems, and real-speaker references, reducing automatic-judge and teacher-selection explanations. EchoLoc therefore provides evidence that explicit
acoustic planning is a useful mechanism, not merely a description of better synthetic
data. The mechanism has costs and limits: training
still relies on synthetic literary supervision, and noisy, overlapping, multilingual conversation remains underexplored.

\section*{Acknowledgments}
This work was supported by the National Natural Science Foundation of China
(Grant No.~U23B2053) and the Xizang Autonomous Region Science and Technology
Plan Project (Grant No.~XZ202601ZD0010).

\bibliography{aaai2027}

@article{gpt4o,
  title   = {{GPT-4o} System Card},
  author  = {{OpenAI}},
  journal = {arXiv preprint arXiv:2410.21276},
  year    = {2024}
}

@article{qwen25omni,
  title   = {{Qwen2.5-Omni} Technical Report},
  author  = {Xu, Jin and Guo, Zhifang and He, Jinzheng and Hu, Hangrui and
             He, Ting and Bai, Shuai and Chen, Keqin and Wang, Jialin and
             Fan, Yang and Dang, Kai and Zhang, Bin and Wang, Xiong and
             Chu, Yunfei and Lin, Junyang},
  journal = {arXiv preprint arXiv:2503.20215},
  year    = {2025}
}

@article{qwen3omni,
  author = {Jin Xu and Zhifang Guo and Hangrui Hu and Yunfei Chu and
            Xiong Wang and Jinzheng He and Yuxuan Wang and Xian Shi and
            Ting He and Xinfa Zhu and Yuanjun Lv and Yongqi Wang and
            Dake Guo and He Wang and Linhan Ma and Pei Zhang and
            Xinyu Zhang and Hongkun Hao and Zishan Guo and Baosong Yang and
            Bin Zhang and Ziyang Ma and Xipin Wei and Shuai Bai and
            Keqin Chen and Xuejing Liu and Peng Wang and Mingkun Yang and
            Dayiheng Liu and Xingzhang Ren and Bo Zheng and Rui Men and
            Fan Zhou and Bowen Yu and Jianxin Yang and Le Yu and
            Jingren Zhou and Junyang Lin},
  title = {{Qwen3-Omni} Technical Report},
  journal = {arXiv preprint arXiv:2509.17765},
  year = {2025}
}

@inproceedings{speechgpt,
  title     = {{SpeechGPT}: Empowering Large Language Models with Intrinsic
               Cross-Modal Conversational Abilities},
  author    = {Zhang, Dong and Li, Shimin and Zhang, Xin and Zhan, Jun and
               Wang, Pengyu and Zhou, Yaqian and Qiu, Xipeng},
  booktitle = {Findings of the Association for Computational Linguistics:
               EMNLP 2023},
  pages     = {15757--15773},
  year      = {2023}
}

@article{moshi,
  title   = {Moshi: a speech-text foundation model for real-time dialogue},
  author  = {D{\'e}fossez, Alexandre and Mazar{\'e}, Laurent and Orsini, Manu and
             Royer, Am{\'e}lie and P{\'e}rez, Patrick and J{\'e}gou, Herv{\'e} and
             Grave, Edouard and Zeghidour, Neil},
  journal = {arXiv preprint arXiv:2410.00037},
  year    = {2024}
}

@article{llamaomni,
  title   = {{LLaMA-Omni}: Seamless Speech Interaction with Large Language Models},
  author  = {Fang, Qingkai and Guo, Shoutao and Zhou, Yan and Ma, Zhengrui and
             Zhang, Shaolei and Feng, Yang},
  journal = {arXiv preprint arXiv:2409.06666},
  year    = {2024}
}

@article{miniomni,
  title   = {Mini-Omni: Language Models Can Hear, Talk While Thinking in
             Streaming},
  author  = {Xie, Zhifei and Wu, Changqiao},
  journal = {arXiv preprint arXiv:2408.16725},
  year    = {2024}
}

@article{instructtts,
  title   = {{InstructTTS}: Modelling Expressive {TTS} in Discrete Latent Space
             with Natural Language Style Prompt},
  author  = {Yang, Dongchao and Liu, Songxiang and Huang, Rongjie and
             Weng, Chao and Meng, Helen},
  journal = {IEEE/ACM Transactions on Audio, Speech, and Language Processing},
  volume  = {32},
  pages   = {2913--2925},
  year    = {2024}
}

@inproceedings{textrolspeech,
  title     = {{TextrolSpeech}: A Text Style Control Speech Corpus with Codec
               Language Text-to-Speech Models},
  author    = {Ji, Shengpeng and Zuo, Jialong and Fang, Minghui and
               Jiang, Ziyue and Chen, Feiyang and Duan, Xinyu and
               Huai, Baoxing and Zhao, Zhou},
  booktitle = {ICASSP},
  year      = {2024}
}

@inproceedings{voxinstruct,
  title     = {{VoxInstruct}: Expressive Human Instruction-to-Speech Generation
               with Unified Multilingual Codec Language Modelling},
  author    = {Zhou, Yixuan and Qin, Xiaoyu and Jin, Zeyu and Zhou, Shuoyi and
               Lei, Shun and Zhou, Songtao and Wu, Zhiyong and Jia, Jia},
  booktitle = {Proceedings of the 32nd ACM International Conference on
               Multimedia},
  pages     = {554--563},
  year      = {2024}
}

@article{controlspeech,
  title   = {{ControlSpeech}: Towards Simultaneous Zero-shot Speaker Cloning and
             Zero-shot Language Style Control with Decoupled Codec},
  author  = {Ji, Shengpeng and Zuo, Jialong and Wang, Wen and Fang, Minghui and
             Zheng, Siqi and Chen, Qian and Jiang, Ziyue and Huang, Hai and
             Wang, Zehan and Cheng, Xize and Zhao, Zhou},
  journal = {arXiv preprint arXiv:2406.01205},
  year    = {2024}
}

@article{cosyvoice2,
  title   = {{CosyVoice} 2: Scalable Streaming Speech Synthesis with Large
             Language Models},
  author  = {Du, Zhihao and Wang, Yuxuan and Chen, Qian and Shi, Xian and
             Lv, Xiang and Zhao, Tianyu and Gao, Zhifu and Yang, Yexin and
             Gao, Changfeng and Wang, Hui and others},
  journal = {arXiv preprint arXiv:2412.10117},
  year    = {2024}
}

@inproceedings{emovoice,
  title     = {{EmoVoice}: {LLM}-based Emotional Text-To-Speech Model with
               Freestyle Text Prompting},
  author    = {Yang, Guanrou and Yang, Chen and Chen, Qian and Ma, Ziyang and
               Chen, Wenxi and Wang, Wen and Wang, Tianrui and Yang, Yifan and
               Niu, Zhikang and Liu, Wenrui and others},
  booktitle = {Proceedings of the 33rd ACM International Conference on
               Multimedia (MM '25)},
  year      = {2025},
  note      = {arXiv:2504.12867}
}

@inproceedings{indextts2,
  title     = {{IndexTTS2}: A Breakthrough in Emotionally Expressive and
               Duration-Controlled Auto-Regressive Zero-Shot Text-to-Speech},
  author    = {Zhou, Siyi and Zhou, Yiquan and He, Yi and Zhou, Xun and
               Wang, Jinchao and Deng, Wei and Shu, Jingchen},
  booktitle = {Proceedings of the AAAI Conference on Artificial Intelligence},
  year      = {2026},
  note      = {arXiv:2506.21619}
}

@inproceedings{emosphere,
  title     = {{EmoSphere-TTS}: Emotional Style and Intensity Modeling via
               Spherical Emotion Vector for Controllable Emotional
               Text-to-Speech},
  author    = {Cho, Deok-Hyeon and Oh, Hyung-Seok and Kim, Seung-Bin and
               Lee, Sang-Hoon and Lee, Seong-Whan},
  booktitle = {Interspeech 2024},
  pages     = {1810--1814},
  year      = {2024},
  doi       = {10.21437/Interspeech.2024-398}
}

@article{emospherepp,
  title   = {{EmoSphere++}: Emotion-Controllable Zero-Shot Text-to-Speech via
             Emotion-Adaptive Spherical Vector},
  author  = {Cho, Deok-Hyeon and Oh, Hyung-Seok and Kim, Seung-Bin and
             Lee, Seong-Whan},
  journal = {IEEE Transactions on Affective Computing},
  year    = {2025},
  note    = {arXiv:2411.02625}
}

@inproceedings{wescon,
  title     = {Word-Level Emotional Expression Control in Zero-Shot
               Text-to-Speech Synthesis},
  author    = {Wang, Tianrui and Wang, Haoyu and Ge, Meng and Gong, Cheng and
               Qiang, Chunyu and Ma, Ziyang and Huang, Zikang and
               Yang, Guanrou and Wang, Xiaobao and Chng, Eng Siong and
               Chen, Xie and Wang, Longbiao and Dang, Jianwu},
  booktitle = {Advances in Neural Information Processing Systems (NeurIPS)},
  year      = {2025},
  note      = {arXiv:2509.24629}
}

@article{saslm,
  title         = {Bridging What the Model Thinks and How It Speaks:
                   Expressive Speech Generation via Self-Aware
                   Intent-Realization Alignment},
  author        = {Wang, Kuang and Wei, Lai and Lin, Ping
                   and Bai, Qibing and Fang, Wenkai and Zhou, Li
                   and Jiang, Feng and Jiang, Zhongjie and Huang, Jun
                   and Wang, Yannan and Li, Haizhou},
  journal       = {arXiv preprint arXiv:2604.11424},
  year          = {2026},
  eprint        = {2604.11424},
  archivePrefix = {arXiv},
  primaryClass  = {cs.CL},
  doi           = {10.48550/arXiv.2604.11424}
}

@inproceedings{ultravoice,
  author = {Tu, Wenming and Yang, Guanrou and Yan, Ruiqi and Chen, Wenxi and
            Ma, Ziyang and Kang, Yipeng and Yu, Kai and Chen, Xie and Zheng, Zilong},
  title = {{UltraVoice}: Scaling Fine-Grained Style-Controlled Speech Conversations for Spoken Dialogue Models},
  booktitle = {Findings of the {Association for Computational Linguistics}: {EMNLP} 2026},
  year = {2026},
  month = oct,
  pages = {37897--37914},
  address = {Budapest, Hungary},
  publisher = {Association for Computational Linguistics},
  doi = {10.18653/2026.findings-emnlp.1771},
  url = {https://aclanthology.org/2026.findings-emnlp.1771/}
}

@article{miniomnireasoner,
  title   = {{Mini-Omni-Reasoner}: Token-Level Thinking-in-Speaking in Large
             Speech Models},
  author  = {Xie, Zhifei and others},
  journal = {arXiv preprint arXiv:2508.15827},
  year    = {2025}
}

@inproceedings{shanks,
  author = {Chiang, Cheng-Han and Wang, Xiaofei and Li, Linjie and
            Lin, Chung-Ching and Lin, Kevin and Liu, Shujie and
            Wang, Zhendong and Yang, Zhengyuan and Lee, Hung-yi and Wang, Lijuan},
  title = {{Shanks}: Simultaneous Hearing and Thinking for Spoken Language Models},
  booktitle = {Proceedings of the 64th Annual Meeting of the {Association for Computational Linguistics} (Volume 1: Long Papers)},
  year = {2026},
  month = jul,
  pages = {8951--8972},
  address = {San Diego, California, United States},
  publisher = {Association for Computational Linguistics},
  doi = {10.18653/v1/2026.acl-long.404},
  url = {https://aclanthology.org/2026.acl-long.404/}
}

@article{goatslm,
  title   = {{GOAT-SLM}: A Spoken Language Model with Paralinguistic and Speaker
             Characteristic Awareness},
  author  = {Chen, Hongjie and Li, Zehan and Song, Yaodong and Deng, Wenming and
             Yao, Yian and Zhang, Yu and Lv, Hang and Zhu, Xuechao and
             Kang, Jian and Lian, Jie and Li, Jie and Wang, Chao and
             Song, Shuangyong and Li, Yuxuan and He, Zhongjiang and Li, Xuelong},
  journal = {arXiv preprint arXiv:2507.18119},
  year    = {2025}
}

@inproceedings{agentsteertts,
  title     = {{AgentSteerTTS}: A Multi-Agent Closed-Loop Framework for
               Composite-Instruction Text-to-Speech},
  author    = {Kang, Bin and Wen, Shaoguo and Fan, Yang and Wu, Shunlong and
               Wang, Junjie and Li, Yulin and Zhao, Junzhi and Wang, Junle and
               Tian, Zhuotao},
  booktitle = {Proceedings of the 43rd International Conference on Machine
               Learning (ICML)},
  series    = {PMLR},
  volume    = {306},
  year      = {2026},
  note      = {arXiv:2605.17583}
}

@inproceedings{selfinstruct,
  title     = {{Self-Instruct}: Aligning Language Models with Self-Generated
               Instructions},
  author    = {Wang, Yizhong and Kordi, Yeganeh and Mishra, Swaroop
               and Liu, Alisa and Smith, Noah A. and Khashabi, Daniel
               and Hajishirzi, Hannaneh},
  booktitle = {Proceedings of the 61st Annual Meeting of the Association
               for Computational Linguistics (Volume 1: Long Papers)},
  pages     = {13484--13508},
  year      = {2023},
  month     = jul,
  address   = {Toronto, Canada},
  publisher = {Association for Computational Linguistics},
  doi       = {10.18653/v1/2023.acl-long.754},
  url       = {https://aclanthology.org/2023.acl-long.754/}
}

@inproceedings{wizardlm,
  title     = {{WizardLM}: Empowering Large Language Models to Follow Complex
               Instructions},
  author    = {Xu, Can and Sun, Qingfeng and Zheng, Kai and Geng, Xiubo and
               Zhao, Pu and Feng, Jiazhan and Tao, Chongyang and Jiang, Daxin},
  booktitle = {International Conference on Learning Representations (ICLR)},
  year      = {2024}
}

@inproceedings{reflexion,
  title     = {Reflexion: Language Agents with Verbal Reinforcement Learning},
  author    = {Shinn, Noah and Cassano, Federico and Gopinath, Ashwin
               and Narasimhan, Karthik and Yao, Shunyu},
  booktitle = {Advances in Neural Information Processing Systems},
  volume    = {36},
  pages     = {8634--8652},
  year      = {2023},
  url       = {https://proceedings.neurips.cc/paper_files/paper/2023/hash/1b44b878bb782e6954cd888628510e90-Abstract-Conference.html}
}

@inproceedings{selfrefine,
  title     = {Self-Refine: Iterative Refinement with Self-Feedback},
  author    = {Madaan, Aman and Tandon, Niket and Gupta, Prakhar and
               Hallinan, Skyler and Gao, Luyu and Wiegreffe, Sarah and
               Alon, Uri and Dziri, Nouha and Prabhumoye, Shrimai and
               Yang, Yiming and Welleck, Sean and Majumder, Bodhisattwa Prasad and
               Gupta, Shashank and Yazdanbakhsh, Amir and Clark, Peter},
  booktitle = {Advances in Neural Information Processing Systems (NeurIPS)},
  year      = {2023}
}

@inproceedings{critic,
  title     = {{CRITIC}: Large Language Models Can Self-Correct with
               Tool-Interactive Critiquing},
  author    = {Gou, Zhibin and Shao, Zhihong and Gong, Yeyun and Shen, Yelong and
               Yang, Yujiu and Duan, Nan and Chen, Weizhu},
  booktitle = {International Conference on Learning Representations (ICLR)},
  year      = {2024}
}

@inproceedings{star,
  title     = {{STaR}: Bootstrapping Reasoning With Reasoning},
  author    = {Zelikman, Eric and Wu, Yuhuai and Mu, Jesse and Goodman, Noah D.},
  booktitle = {Advances in Neural Information Processing Systems (NeurIPS)},
  year      = {2022}
}

@article{voyager,
  title   = {Voyager: An Open-Ended Embodied Agent with Large Language Models},
  author  = {Wang, Guanzhi and Xie, Yuqi and Jiang, Yunfan and Mandlekar, Ajay and
             Xiao, Chaowei and Zhu, Yuke and Fan, Linxi and Anandkumar, Anima},
  journal = {arXiv preprint arXiv:2305.16291},
  year    = {2023}
}

@inproceedings{nrcvad,
  title     = {Obtaining Reliable Human Ratings of Valence, Arousal, and
               Dominance for 20,000 {English} Words},
  author    = {Mohammad, Saif M.},
  booktitle = {Proceedings of the 56th Annual Meeting of the Association for
               Computational Linguistics (Volume 1: Long Papers)},
  pages     = {174--184},
  year      = {2018},
  address   = {Melbourne, Australia}
}

@inproceedings{speechcraft,
  title     = {{SpeechCraft}: A Fine-Grained Expressive Speech Dataset with
               Natural Language Description},
  author    = {Jin, Zeyu and Jia, Jia and Wang, Qixin and Li, Kehan
               and Zhou, Shuoyi and Zhou, Songtao and Qin, Xiaoyu
               and Wu, Zhiyong},
  booktitle = {Proceedings of the 32nd ACM International Conference on
               Multimedia},
  pages     = {1255--1264},
  year      = {2024},
  publisher = {Association for Computing Machinery},
  doi       = {10.1145/3664647.3681674}
}

@article{vstyle,
  title   = {{VStyle}: A Benchmark for Voice Style Adaptation with Spoken
             Instructions},
  author  = {Zhan, Jun and Han, Mingyang and Xie, Yuxuan and Wang, Chen and
             Zhang, Dong and Huang, Kexin and Shi, Haoxiang and
             Wang, DongXiao and Song, Tengtao and Cheng, Qinyuan and
             Li, Shimin and Song, Jun and Qiu, Xipeng and Zheng, Bo},
  journal = {arXiv preprint arXiv:2509.09716},
  year    = {2025}
}

@article{echomind,
  title   = {{EchoMind}: An Interrelated Multi-level Benchmark for Evaluating
             Empathetic Speech Language Models},
  author  = {Zhou, Li and Yu, Lutong and Lyu, You and Lin, Yihang and
             Zhao, Zefeng and Ao, Junyi and Zhang, Yuhao and Wang, Benyou and
             Li, Haizhou},
  journal = {arXiv preprint arXiv:2510.22758},
  year    = {2025}
}

@article{paras2s,
  title   = {{ParaS2S}: Benchmarking and Aligning Spoken Language Models for
             Paralinguistic-aware Speech-to-Speech Interaction},
  author  = {Yang, Shu-wen and Tu, Ming and Liu, Andy T. and Qu, Xuankai and
             Lee, Hung-yi and Lu, Liang and Wang, Yannan and Wu, Yuxuan},
  journal = {arXiv preprint arXiv:2511.08723},
  year    = {2025}
}

@inproceedings{ceaeval,
  title     = {Evaluating the Expressive Appropriateness of Speech in Rich Contexts},
  author    = {Wang, Tianrui and Ma, Ziyang and Peng, Yizhou and Wang, Haoyu and
               Niu, Zhikang and Huang, Zikang and Wu, Yihao and Chao, Yi-Wen and
               Jiang, Yu and Lu, Yuheng and Yang, Guanrou and Li, Xuanchen and
               Liu, Hexin and Qiang, Chunyu and Gong, Cheng and Yang, Yifan and
               Liu, Tianchi and Wang, Junyu and Hou, Nana and Ge, Meng and
               You, Fuming and Yang, Wei and Sun, Zhongqian and Hu, Haifeng and
               Wang, Xiaobao and Chng, Eng Siong and Chen, Xie and
               Wang, Longbiao and Dang, Jianwu},
  booktitle = {Proceedings of the 64th Annual Meeting of the Association for
               Computational Linguistics (Volume 1: Long Papers)},
  pages     = {9088--9106},
  year      = {2026},
  doi       = {10.18653/v1/2026.acl-long.411}
}

@inproceedings{emos,
  title     = {{EmoS}: A Theory-Grounded Framework for Evaluating and
               Aligning Emotional Intelligence in Spoken Language Models},
  author    = {Wang, Junyu and Zhang, Siyuan and Jiang, Peiyuan and
               Zong, Jian and Zhang, Jingyu and Wang, Tianrui and
               Lin, Yuqin and Chen, Zhenghui and Xie, Shuqing and
               Ma, Ziyang and Ge, Meng and Wang, Xiaobao and
               Wang, Longbiao and Dang, Jianwu},
  booktitle = {Proceedings of the 34th ACM International Conference on
               Multimedia (MM '26)},
  year      = {2026},
  note      = {arXiv:2608.09189}
}


\end{document}